\pdfoutput=1
\documentclass[journal,twoside,web]{ieeecolor}
\usepackage[T1]{fontenc}
\usepackage{cite}
\usepackage[mathlines,switch]{lineno}
\usepackage{multicol,multirow}
\usepackage{epsfig}
\usepackage[T1]{fontenc}
\usepackage[utf8]{inputenc}
\usepackage[english]{babel}
\usepackage{booktabs}
\usepackage{xr}
\usepackage{microtype}
\usepackage{csquotes} %
\usepackage{textcomp} %

\usepackage{siunitx}
\usepackage{algorithm} %
\usepackage{algorithmic}
\usepackage{newunicodechar}
\usepackage{pifont}
\usepackage{soul} %

\usepackage{amsmath}
\usepackage{amsfonts}
\usepackage{amssymb}
\expandafter\let\csname proof\endcsname\relax
\expandafter\let\csname endproof\endcsname\relax
\usepackage{amsthm}
\usepackage{amsopn}
\usepackage[cmintegrals]{newtxmath}
\usepackage{newtxtext}

\usepackage{bm}

\usepackage{graphicx}
\graphicspath{{figures/}}
\usepackage{xcolor}
\usepackage[skip=2pt]{subcaption}
\DeclareCaptionLabelSeparator{ieeefigsep}{.\nobreakspace\nobreakspace}
\usepackage{tikz}

\usepackage{multirow}
\usepackage{longtable} %
\usepackage{tabu}
\usepackage{booktabs}
\usepackage{tabularx}

\usepackage{calc}
\usepackage{todonotes} %
\usepackage{xifthen} %
\usepackage{xparse} %
\usepackage{etoolbox} %
\usepackage{xstring}
\usepackage{xspace} %

\usepackage{url}

\usepackage{url}
\usepackage{lipsum}

\usepackage{generic}
\usepackage{etoolbox}
\patchcmd{\thebibliography}{plus pt}{plus 1pt}{}{}

\usepackage{cleveref}
\crefname{table}{Table}{Tables} %
\crefname{figure}{Fig.}{Fig.} %
\crefname{section}{Section}{Section} %
\crefname{equation}{Equation}{Equation} %

\newcommand*{\norm}[2][]{\left\lVert#2\right\rVert_{#1}}

\newcommand*{\twonorm}[1]{\norm[2]{#1}}

\newcommand*{\C}{\mathbb{C}}

\newcommand*{\mat}[1]{\bm{#1}}

\renewcommand*{\vec}[1]{\bm{#1}}

\newcommand*{\adj}{^*}
\newcommand*{\fun}[1]{#1}
\newcommand*{\funal}[1]{\mathcal{#1}}

\newcommand*{\wavelength}{\lambda}

\newcommand{\ie}{i.e.\@\xspace} %
\newcommand{\eg}{e.g.\@\xspace} %
\newcommand{\etal}{\textit{et al.\@}\xspace}

\newcommand{\invivo}{\textit{in vivo}\xspace}

\newcommand{\NineLD}{\num{9}L-D\xspace}

\title{Statistical Properties of Self-Supervised Reconstruction: Analysis and Application to Ultrafast Ultrasound Imaging}
\author{{Adrien Besson, \IEEEmembership{Member, IEEE}}
\thanks{This work has been submitted to the IEEE for possible publication. Copyright may be transferred without notice, after which this version may no longer be accessible.}
\thanks{A. Besson is with eMyoSound SAS, Paris, France (e-mail: adrien.besson@emyosound.com).}}

\begin{document}
\bstctlcite{IEEEexample:BSTcontrol}

\maketitle

\begin{abstract}
	Self-supervised reconstruction trains on noisy measurements, without reference images. 
	Its output depends on two choices: the loss and the quantity the network predicts. Using Bregman divergence optimality and target unbiasedness, we derive two admissibility conditions under which self-supervised training recovers the minimum-mean-square-error estimate of the noise-free target.
	Applying this analysis to ultrafast ultrasound imaging, we show that several previously proposed losses violate these conditions.
	We also show that supervised training against a full compound retains a predictable fraction of the input noise whenever the target contains the input.
	Because conditional-mean estimation discards the signal power associated with the conditional variance, the reconstruction loses brightness as the local signal-to-noise ratio decreases with depth.
	We model this power loss and correct it with an admissible self-supervised power estimator based on the Itakura--Saito divergence.
	We adapt Noise2Inverse by training on disjoint plane-wave groups, fed to the network as separate channels to expose the local signal-to-noise ratio through angular coherence.
	It requires no reference acquisition and uses three of 87 plane waves at deployment.
	In vivo, it raises the carotid generalized contrast-to-noise ratio from 0.722 for delay-and-sum to 0.838, against 0.828 for supervised training and 0.884 for the full compound.
	With training sequences of 6 to 29 insonifications, it improves the tissue-to-clutter ratio by \SIrange{1.3}{2.2}{\decibel} over supervised training.
	The power estimator reduces the depth-dependent power loss from up to \SI{10}{\decibel} to within \SI{1.5}{\decibel} of the full compound.
	It also transfers to a second probe without retraining.
\end{abstract}


\section{Introduction}
\label{sec_intro}

\IEEEPARstart{U}{ltrafast} ultrasound (UFUS) imaging insonifies the medium with unfocused waves, such as plane waves (PWs) or diverging waves. 
It reaches frame rates of several thousand images per second, but its image quality is lower than that of traditional focused imaging~\cite{tanter_ultrafast_2014}. 
Coherent compounding (CC) recovers part of this quality by averaging, in phase, the images of several insonifications steered at different angles~\cite{montaldo_coherent_2009}. 
However, each new insonification lowers the frame rate and tissue motion limits the number of insonifications that can be compounded. 
Obtaining high image quality from only a few insonifications is therefore a central problem in UFUS.

Many methods improve image quality by adapting or replacing delay-and-sum (DAS) beamforming~\cite{synnevag_adaptive_2007, lediju_short-lag_2011, mallart_adaptive_1994}. 
Coherence-factor weighting~\cite{mallart_adaptive_1994}, for instance, suppresses incoherent noise but markedly alters the speckle and the tissue texture. 
Another line of work treats UFUS reconstruction as a linear inverse problem, as in computed tomography (CT)~\cite{besson_ultrafast_2018}. 
This opens the door to the deep-learning methods developed for CT~\cite{jin_deep_2017}. In particular, neural networks have been trained to reconstruct an image from a few insonifications, with the full compound, \ie the CC image of the whole sequence, as the target~\cite{gasse_high-quality_2017, perdios_cnn-based_2022, vinals_kl_2023}.

These methods are supervised. 
They need a high-quality target for every training frame, and the full compound is hard to obtain \invivo. 
Gasse \etal~\cite{gasse_high-quality_2017} train with the mean squared error~(MSE) against this target. 
Since the target contains the input insonifications, their network partly reproduces its own input and leaves a noise floor in anechoic regions~(Section~\ref{subsec_n2i}). Perdios \etal~\cite{perdios_cnn-based_2022} and Vi\~{n}als \etal~\cite{vinals_kl_2023} replace the MSE by the mean signed logarithmic absolute error~(MSLAE), and by the MSLAE with a Kullback--Leibler~(KL) term, respectively. 
Neither work says which estimate these losses converge to, and we show that neither is the minimum-mean-square-error~(MMSE) estimate~(Section~\ref{subsec_loss}).

Self-supervised learning does not need the full compound. Noise2Noise showed that pairs of measurements of the same scene with independent noise are enough~\cite{lehtinen_noise2noise_2018}. 
Noise2Inverse (N2I) carried this idea over to inverse problems, by partitioning the measurements of a single acquisition and reconstructing independent subsets~\cite{hendriksen_noise2inverse_2020}. 
In ultrasound, related work splits the steering angles of an acquisition into two groups and trains a network to map one compounded image to the other~\cite{asgariandehkordi_lightweight_2026, jung_unsupervised_2024, huang_self-supervised_2026}. 
At deployment, these networks receive both groups, so the full acquisition is still needed and the frame rate is that of the full sequence. 

In this work, we adapt N2I to few-insonification UFUS imaging. 
A full sequence acquired for training is split into disjoint groups of insonifications, and the network maps the image of one group to the compound of the others. 
Because the groups are disjoint, their acquisition noise is independent under our noise model. 
At deployment, only one group is acquired and passed once through the network. 
The full sequence is thus needed for training, but not for imaging.

This work makes three main contributions.
\begin{enumerate}\setlength{\itemsep}{0pt}\setlength{\topsep}{2pt}
	\item \emph{Admissibility analysis and supervision bias in self-supervised reconstruction.} Drawing on Bregman divergence optimality and target unbiasedness, we specify two admissibility conditions on the loss function and predicted quantity required for Noise2Inverse to recover the MMSE estimate of the noise-free target. 
	We use this framework to explain why previously proposed UFUS losses do not generally converge to this estimator.
	We quantify the noise-floor bias introduced by supervised training when the reference target contains the input measurements.

	\item \emph{Analysis and correction of MMSE power loss.} Using the conditional-variance decomposition of the MMSE estimator, we analyze why conditional-mean reconstruction systematically underestimates signal power in low-SNR regions. 
	We derive a predictive model of this loss and introduce an admissible, self-supervised power estimator based on the Itakura--Saito divergence.

	\item \emph{Reference-free UFUS reconstruction.} We adapt Noise2Inverse to UFUS imaging using disjoint insonification groups and a coherence-based input representation. 
	We validate the method \invivo, on a held-out phantom and on a second probe.
	We investigate its robustness to training budget and network architecture.
\end{enumerate}
The code and information on the datasets will be available at \url{https://github.com/AdriBesson/self_supervised_ultrasound}.

\section{Self-Supervised Few-Insonification Imaging}
\label{sec_ss_imaging}
\begin{figure}[!htb]
	\centering
	\includegraphics[width=\columnwidth]{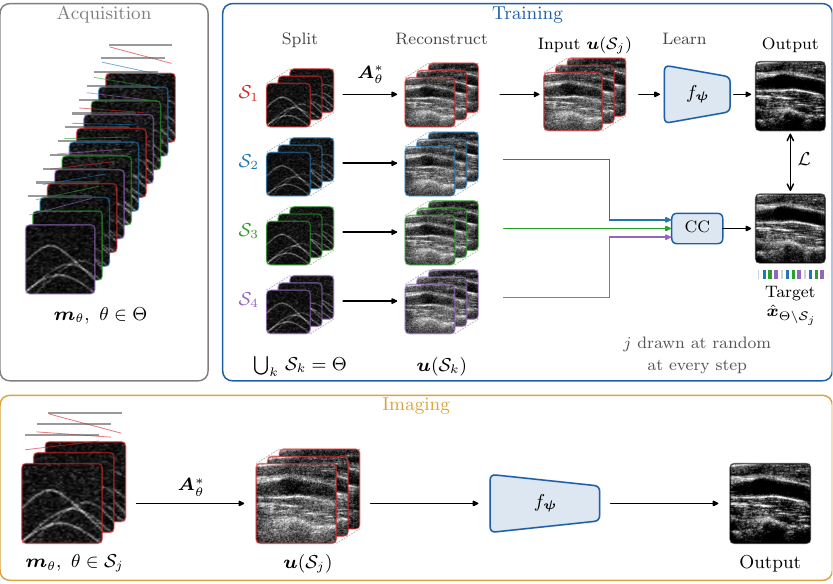}
	\caption{Self-supervised few-insonification imaging.
		\emph{Acquisition:} a UFUS sequence $\Theta$ records the raw data $\vec{m}_\theta$ of $N$ insonifications.
		\emph{Training:} the sequence is partitioned into disjoint groups $\mathcal{S}_k$, each beamformed into its image $\hat{\vec{x}}_k$.
		The network $\fun{f}_{\vec{\psi}}$ maps the input of a random group $j$ to the coherent compound of the other groups, $\hat{\vec{x}}_{\Theta\setminus\mathcal{S}_j}$, whose insonifications are marked by ticks.
		\emph{Imaging:} one group is acquired, beamformed and passed once through the network.
		Shown: $N = 12$ and $K = 4$ groups. Experiments: $N = 87$ and $K = 29$. Images: carotid of volunteer 008.}
	\label{fig_pipeline}
\end{figure}

Fig.~\ref{fig_pipeline} summarizes the approach.
A full UFUS sequence is acquired for training only.
Its insonifications are split into disjoint groups, and a network learns to map the image of one group to the compound of the others, never using the full compound as target.
At deployment, a single group is acquired, at the frame rate of that group, and passed once through the network.

\subsection{Image Formation Model}
\label{subsec_image_formation}
Consider a US probe with $N_{el}$ piezoelectric elements, used in pulse-echo mode.
It transmits a UFUS imaging sequence into the medium and records the echoes backscattered by local variations of acoustic impedance.
The sequence is a set $\Theta = \{\theta_1, \ldots, \theta_N\}$ of $N$ insonifications fired one after the other.
Each configuration $\theta$ gathers the transmit and receive settings of one insonification, \eg the steering angle for PWs.
For each insonification, the $N_{el}$ elements record $N_t$ samples of per-channel raw data, gathered in $\vec{m}_\theta \in \C^{N_t \times N_{el}}$.
The tissue reflectivity $\vec{x} \in \C^{N_x \times N_z}$ is the image of the impedance variations on a grid of $N_x \times N_z$ pixels.
Each insonification is a linear measurement of the reflectivity, with a forward operator $\mat{A}_\theta : \C^{N_x \times N_z} \rightarrow \C^{N_t \times N_{el}}$:
\begin{equation}
	\label{eq_inv_problem}
	\vec{m}_\theta = \mat{A}_\theta \vec{x} + \vec{n}_\theta,
	\; \theta \in \Theta,
\end{equation}
where the acquisition noise $\vec{n}_\theta$ has zero mean and is independent across insonifications.
It models what changes independently from one insonification to the next, \eg electronic noise.
Under standard UFUS assumptions, $\mat{A}_\theta$ is akin to a quadratic Radon transform in 2D~\cite{besson_ultrafast_2018}.
DAS applies the adjoint $\mat{A}_\theta\adj$ to the per-channel raw data and CC averages the individual images.
For a subset $\mathcal{S} \subseteq \Theta$, the DAS image is therefore
\begin{equation}
	\label{eq_das_reconstruction}
	\hat{\vec{x}}_{\mathcal{S}}
	= \frac{1}{\lvert \mathcal{S} \rvert}
	  \sum_{\theta \in \mathcal{S}} \mat{A}_\theta\adj \vec{m}_\theta ,
\end{equation}
where $\lvert \mathcal{S} \rvert$ is the number of insonifications in $\mathcal{S}$.

Substituting~\eqref{eq_inv_problem} into~\eqref{eq_das_reconstruction} splits each image into signal and noise components:
\begin{equation}\label{eq_signal_noise}
	\hat{\vec{x}}_{\mathcal{S}} = \vec{s}_{\mathcal{S}} + \vec{n}'_{\mathcal{S}},
	\;
	\vec{s}_{\mathcal{S}} = \frac{1}{\lvert \mathcal{S} \rvert}
	\sum_{\theta \in \mathcal{S}} \mat{A}_\theta\adj \mat{A}_\theta \vec{x},
	\;
	\vec{n}'_{\mathcal{S}} = \frac{1}{\lvert \mathcal{S} \rvert}
	\sum_{\theta \in \mathcal{S}} \mat{A}_\theta\adj \vec{n}_\theta .
\end{equation}
The signal $\vec{s}_{\mathcal{S}}$ is the DAS image of the noise-free data.
Since DAS is linear, the noise $\vec{n}'_{\mathcal{S}}$ has zero mean.
The same split holds over the receive elements, because the images of disjoint sub-apertures sum to the single-insonification image.

\subsection{Self-Supervised Training}
\label{subsec_n2i_transmits}
\label{subsec_training_imaging}
\label{subsec_loss}
Let $\mathcal{P} = \{\mathcal{S}_1, \ldots, \mathcal{S}_K\}$ be a partition of $\Theta$ into $K$ disjoint groups, and $\hat{\vec{x}}_k = \hat{\vec{x}}_{\mathcal{S}_k} = \vec{s}_k + \vec{n}'_k$ the image of group $k$.
At each training step, a group $j$ is drawn at random.
The network $\fun{f}_{\vec{\psi}}$, with weights $\vec{\psi}$, predicts a function of the image of the other groups from the image of group $j$.
In general form, the loss reads
\begin{equation}\label{eq_general_loss}
	\funal{L}_{\ell, g}(\vec{\psi}) = \mathbb{E}\; \ell\big(g(\hat{\vec{x}}_{\Theta \setminus \mathcal{S}_j}),\, \fun{f}_{\vec{\psi}}(\hat{\vec{x}}_j)\big),
\end{equation}
where $g$ is the function of the target that the network learns to predict and $\ell$ is a cost function.

Training should converge to the estimate obtained with the noise-free target:
\begin{equation}\label{eq_general_estimate}
	\fun{f}^\star_g(\hat{\vec{x}}_j) = \mathbb{E}\Big[\, g(\vec{s}_{\Theta \setminus \mathcal{S}_j}) \;\Big|\; \hat{\vec{x}}_j \Big].
\end{equation}
This is possible if the pair $(\ell, g)$ satisfies two conditions.
First, the cost $\ell$ must be a Bregman divergence~\cite{banerjee_optimality_2005} with the target as first argument so that the network learns $\mathbb{E}[g(\hat{\vec{x}}_{\Theta \setminus \mathcal{S}_j}) \mid \hat{\vec{x}}_j]$.
In addition, the function $g$, or for a vector-valued $g$ a linear combination of its components, must be an unbiased estimator of the noise-free target,
\begin{equation}\label{eq_unbiased}
	\mathbb{E}\big[\, g(\vec{s} + \vec{n}') \mid \vec{s} \,\big] = g(\vec{s}) .
\end{equation}
We call a loss admissible if its pair $(\ell, g)$ meets both conditions which necessary for N2I to converge to a MMSE. 
A loss that is not admissible still trains, but it converges to another estimate.
The MSE with $g$ the identity is admissible.
The magnitude and the power of the image do not.
Two losses developed for supervised UFUS imaging are not admissible either: the MSLAE~\cite{perdios_cnn-based_2022} and the MSLAE with an added KL term~\cite{vinals_kl_2023}.
The MSLAE, an absolute error on signed logarithms, is minimized by the conditional median.
This median equals the conditional mean only for symmetric distributions, and the MSLAE fails the first condition.
The KL term fails the second.
The target noise widens the distributions of log-magnitudes that it compares, which moves the output above the level of the signal.

The choice of the partition follows from~\eqref{eq_general_estimate}.
The groups must be disjoint, so that the noise of the target is independent of the input.
Each group should also sample the configuration space in the same way in order to have similar point-spread functions.
Since $\vec{s}_\Theta$ is their weighted mean by~\eqref{eq_signal_noise}, this gives $\vec{s}_{\mathcal{S}_j} \approx \vec{s}_{\Theta \setminus \mathcal{S}_j} \approx \vec{s}_\Theta$.
It keeps the estimate close to that of the full compound~(Section~\ref{subsec_n2i}) and reduces the power that the estimate loses~(Section~\ref{subsec_power_net}).

In practice, training uses $F$ acquisitions $\{\vec{m}^{(1)}, \ldots, \vec{m}^{(F)}\}$ of different scenes, all made with the same sequence $\Theta$.
Let $\mathcal{G}$ be the family of \emph{admissible groups}, \ie the subsets $\mathcal{S} \subset \Theta$ of the size of the deployed sequence that meet the two conditions above.
Each $\mathcal{S} \in \mathcal{G}$ defines a training pair, with input $\hat{\vec{x}}^{(i)}_{\mathcal{S}}$ and target $\hat{\vec{x}}^{(i)}_{\Theta \setminus \mathcal{S}}$.
At each step, training draws an acquisition $i$ and a group $\mathcal{S} \in \mathcal{G}$~(middle panel of Fig.~\ref{fig_pipeline}), and minimizes
\begin{equation}
	\label{eq_n2i_empirical}
	\hat{\funal{L}}_{\ell, g}(\vec{\psi})
	= \frac{1}{F} \sum_{i=1}^{F}\;
	\mathbb{E}_{\mathcal{S} \sim \mathcal{G}}\;
	\ell\Big(g\big(\hat{\vec{x}}^{(i)}_{\Theta \setminus \mathcal{S}}\big),\,
	\fun{f}_{\vec{\psi}}\big(\hat{\vec{x}}^{(i)}_{\mathcal{S}}\big)\Big).
\end{equation}
Here, $\mathcal{G}$ is a fixed partition of $\Theta$, and each training step draws one of its groups at random as the input~(Section~\ref{subsec_groups}).
Since DAS is linear, every input and target is a weighted mean of single-insonification images.
These images are computed once and stored, and a training step costs only the network pass.
Validation evaluates~\eqref{eq_n2i_empirical} on held-out acquisitions with a fixed set of groups, and we keep the checkpoint with the lowest validation loss.

\subsection{Complex Image and Supervision Bias}
\label{subsec_n2i}
Our first instance of N2I predicts the complex image with the MSE:
\begin{equation}
	\label{eq_n2i_loss}
	\funal{L}(\vec{\psi}) = \mathbb{E}\, \twonorm{\fun{f}_{\vec{\psi}}(\hat{\vec{x}}_j) - \hat{\vec{x}}_{\Theta \setminus \mathcal{S}_j}}^2, 
\end{equation}
where $\twonorm{\cdot}$ is the Euclidean norm over the pixels.
This loss is admissible, and~\eqref{eq_general_estimate} gives the N2I estimate
\begin{equation}
	\label{eq_n2i_minimizer}
	\fun{f}^\star(\hat{\vec{x}}_j) = \mathbb{E}\Big[\, \vec{s}_{\Theta \setminus \mathcal{S}_j} \;\Big|\; \hat{\vec{x}}_j \Big],
\end{equation}
the MMSE estimate of the noise-free image of the rest of the sequence.
This is the 1:X strategy of~\cite{hendriksen_noise2inverse_2020}, since the deployed acquisition fixes the size of the input.
The estimate keeps the phase of the signal, as coherent processing such as Doppler imaging requires, but shrinks its amplitude where the input is noisy~(Section~\ref{subsec_power_net}).

Supervised training uses the full compound $\hat{\vec{x}}_{\Theta}$, which contains the input, whereas N2I leaves the input out.
Comparing the two estimates shows what N2I gains by doing so.
By linearity of~\eqref{eq_das_reconstruction}, $\hat{\vec{x}}_\Theta = \alpha\, \hat{\vec{x}}_j + (1-\alpha)\, \hat{\vec{x}}_{\Theta \setminus \mathcal{S}_j}$, with $\alpha = \lvert \mathcal{S}_j \rvert / N$.
The supervised target thus contains the input with weight $\alpha$.
The supervised minimizer is therefore
\begin{equation}
	\label{eq_sup_minimizer}
	\fun{f}^{\mathrm{sup}}(\hat{\vec{x}}_j)
	= \mathbb{E}\big[\hat{\vec{x}}_\Theta \mid \hat{\vec{x}}_j\big]
	= \alpha\, \hat{\vec{x}}_j + (1-\alpha)\, \fun{f}^\star(\hat{\vec{x}}_j) ,
\end{equation}
and the two estimates differ by a fraction $\alpha$ of what N2I removes from the input:
\begin{equation}\label{eq_sup_diff}
	\fun{f}^{\mathrm{sup}} - \fun{f}^\star = \alpha\, \big(\hat{\vec{x}}_j - \fun{f}^\star(\hat{\vec{x}}_j)\big).
\end{equation}
A simple model of speckle shows what~\eqref{eq_sup_diff} means for the image.
Let the signal and the noise be independent circular Gaussian variables, with powers $\sigma_s^2$ and $\sigma_n^2$ and local SNR $\rho = \sigma_s^2 / \sigma_n^2$.
If the noise-free images of the groups are equal, the N2I estimate shrinks the input,
\begin{equation}
	\label{eq_shrinkage}
	\fun{f}^\star = \frac{\rho}{1+\rho}\, \hat{\vec{x}}_j ,
\end{equation}
and, by~\eqref{eq_sup_diff}, the supervised estimate is $\fun{f}^{\mathrm{sup}} = (1 + \alpha/\rho)\, \fun{f}^\star$.
The two agree in coherent tissue, where $\rho \gg 1$, and differ where the signal is weak.
As $\rho \to 0$, the N2I estimate vanishes.
The supervised estimate tends instead to $\alpha\, \hat{\vec{x}}_j$, a noise floor $20 \log_{10} \alpha$~dB below the input.
This floor is \SI{-29}{\decibel} with 87 insonifications, but only \SI{-6}{\decibel} with six.
N2I does not have this noise floor.
It improves the contrast between tissue and anechoic regions compared to supervised learning, even more on short sequences.

\subsection{Power Estimation for B-Mode Imaging}
\label{subsec_power_net}
In B-mode imaging, one needs the power of the complex image for display purposes.
We demonstrate that the process described in Section~\ref{subsec_n2i} leads to a bias in the estimate of the power.
Put formally, let $\vec{s} = \vec{s}_{\Theta \setminus \mathcal{S}_j}$, and expand $\lvert \vec{s} \rvert^2 = \lvert \fun{f}^\star + (\vec{s} - \fun{f}^\star) \rvert^2$ pixel by pixel.
Given the input $\hat{\vec{x}}_j$, the cross term vanishes, because $\mathbb{E}[\vec{s} - \fun{f}^\star \mid \hat{\vec{x}}_j] = 0$ by~\eqref{eq_n2i_minimizer}.
The last term is the conditional variance $\mathrm{Var}(\vec{s} \mid \hat{\vec{x}}_j) = \mathbb{E}[\lvert \vec{s} - \fun{f}^\star \rvert^2 \mid \hat{\vec{x}}_j]$, such that
\begin{equation}\label{eq_power_split}
	\mathbb{E}\big[\lvert \vec{s} \rvert^2 \mid \hat{\vec{x}}_j\big]
	= \lvert \fun{f}^\star(\hat{\vec{x}}_j) \rvert^2 + \mathrm{Var}(\vec{s} \mid \hat{\vec{x}}_j) .
\end{equation}
The image keeps only the power of the signal that the input determines.
As a result, weak signal at depth comes out too dark~(Section~\ref{subsec_res_depth}), and N2I cannot be used as is for power-based measurements such as attenuation or backscattering coefficients estimation.

Correcting this requires a function $g$ that is an unbiased estimator of the power.
To build one, we sort the insonifications of $\Theta \setminus \mathcal{S}_j$ by steering angle and deal them alternately into two disjoint halves, $\mathcal{A}_j$ and $\mathcal{B}_j$.
Both halves then sample the same angles, and their signals are nearly equal.
By~\eqref{eq_signal_noise}, their DAS images are $\hat{\vec{x}}_{\mathcal{A}_j} = \vec{s}_{\mathcal{A}_j} + \vec{n}'_{\mathcal{A}_j}$ and $\hat{\vec{x}}_{\mathcal{B}_j} = \vec{s}_{\mathcal{B}_j} + \vec{n}'_{\mathcal{B}_j}$, with independent noise realizations.
We therefore let $g$ act on the two halves of the target rather than on its compound, and take
\begin{equation}\label{eq_power_target}
	\begin{gathered}
	g(\hat{\vec{x}}_{\mathcal{A}_j}, \hat{\vec{x}}_{\mathcal{B}_j}) = (\vec{p}_t, \vec{p}_n), \\
	\vec{p}_t = \Big\lvert \frac{\hat{\vec{x}}_{\mathcal{A}_j} + \hat{\vec{x}}_{\mathcal{B}_j}}{2} \Big\rvert^2, \quad
	\vec{p}_n = \Big\lvert \frac{\hat{\vec{x}}_{\mathcal{A}_j} - \hat{\vec{x}}_{\mathcal{B}_j}}{2} \Big\rvert^2 ,
	\end{gathered}
\end{equation}
where $\lvert \cdot \rvert^2$ is taken pixel by pixel, $\vec{p}_t$ is the power image of the target and $\vec{p}_n$ that of its noise.
This $g$ meets the second condition through the difference of its components, which the network estimates as the difference of its two outputs.
Indeed, at pixel $k$, we have:
\begin{equation}\label{eq_power_diff}
	\mathbb{E}[p_{t,k} - p_{n,k} \mid \vec{s}] = \mathrm{Re}\big(s_{\mathcal{A}_j,k}\, \overline{s_{\mathcal{B}_j,k}}\big) = \lvert s_k \rvert^2 - \tfrac{1}{4} \lvert s_{\mathcal{A}_j,k} - s_{\mathcal{B}_j,k} \rvert^2 ,
\end{equation}
with $s_k$ the signal of the target.
The value of $p_{t,k} - p_{n,k}$ is the product of the signals of the two halves which is not biased by the noise.
However, it equals the signal power $\lvert s_k \rvert^2$ only when the halves have the same signal.
Otherwise, it is lower by the residual in~\eqref{eq_power_diff}, which depends on the choice of the partitions.

In order to choose the cost function $\ell$, we rely on the Bregman divergence that matches as much as possible the statistics of the signal power.
In fully developed speckle, the signal power follows an exponential distribution.
Up to a term independent of $\vec{q}$, the negative log-likelihood of exponential laws of means $q_k$ at $p_k$ is the Itakura--Saito divergence~\cite{fevotte_nonnegative_2009}
\begin{equation}\label{eq_itakura_saito}
	\ell(\vec{p}, \vec{q}) = \sum_k \Big( \frac{p_k}{q_k} - \log \frac{p_k}{q_k} - 1 \Big) ,
\end{equation}
applied to each power image.
It is the Bregman divergence of $\phi = -\log$, and it depends only on the ratios $p_k/q_k$.
An error of one decibel then costs the same in bright tissue as in a dark region.
The pair $(\ell, g)$ given by~\eqref{eq_power_target} and~\eqref{eq_itakura_saito} is thus admissible, and its estimate equals the signal power for matched halves.

\begin{figure}[!htb]
	\centering
	\includegraphics[width=\columnwidth]{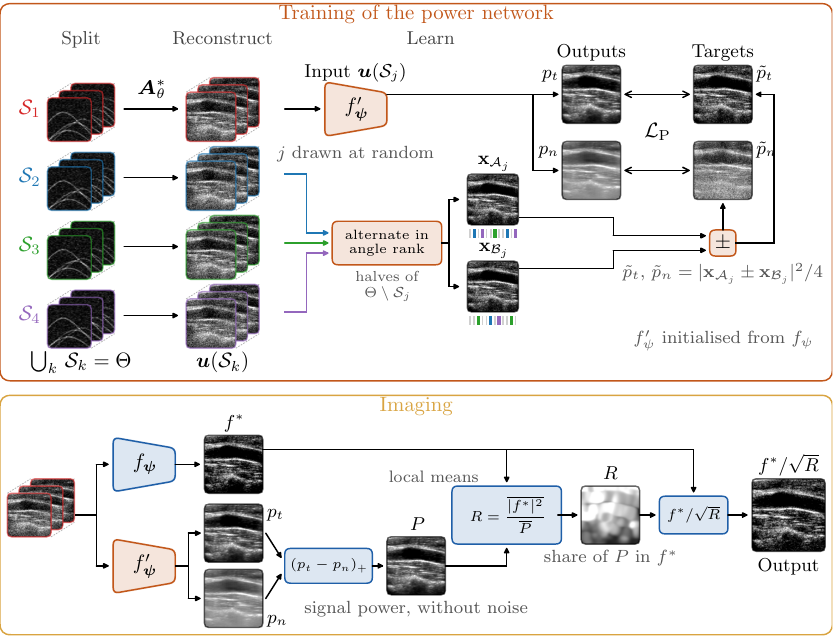}
	\caption{Power estimation.
		\emph{Training:} the insonifications of $\Theta \setminus \mathcal{S}_j$ are dealt alternately, by angle rank, into two halves, whose sum and difference give the power targets $\vec{p}_t$ and $\vec{p}_n$ of~\eqref{eq_power_target}.
		The power network, initialized from the complex network $\fun{f}_{\vec{\psi}}$, predicts both from the input $\vec{u}(\mathcal{S}_j)$ and is trained with the Itakura--Saito divergence.}
	\label{fig_power_pipeline}
\end{figure}

In practice, a second network with the same architecture and input as the first estimates the power~(Fig.~\ref{fig_power_pipeline}).
Its two output channels give log-powers, which keeps its outputs $\fun{f}_{\vec{\psi}'}(\hat{\vec{x}}_j) = (\hat{\vec{p}}_t, \hat{\vec{p}}_n)$ positive.
We fine-tune it from the first network on the same pairs of groups.
Substituting~\eqref{eq_power_target} and~\eqref{eq_itakura_saito} in~\eqref{eq_general_loss} gives its loss,
\begin{equation}\label{eq_power_loss}
	\funal{L}_P(\vec{\psi}') = \mathbb{E}\, \Big[ \ell\big(\vec{p}_t, \hat{\vec{p}}_t\big) + \ell\big(\vec{p}_n, \hat{\vec{p}}_n\big) \Big].
\end{equation}
At imaging time, $P = \max(\hat{\vec{p}}_t - \hat{\vec{p}}_n, 0)$ estimates the signal power.
The ratio $R = (G_\sigma \ast \lvert \fun{f}^\star \rvert^2) / (G_\sigma \ast P)$, with $G_\sigma$ a Gaussian window of $\sigma = 8$ pixels (\SI{1.2}{\milli\meter}), estimates the fraction of the power that $\fun{f}^\star$ keeps, and is clipped to $[0, 1]$.
The corrected image $\fun{f}^\star / \sqrt{R}$, with a gain capped at \SI{20}{\decibel}, keeps the phase, speckle and resolution of $\fun{f}^\star$ and takes the local power of $P$.

\subsection{Revealing the SNR Through the Network Input}
\label{subsec_multitx_network}
The estimates of Sections~\ref{subsec_n2i} and~\ref{subsec_power_net} both depend on the local SNR $\rho$.
Under the Gaussian model, the complex estimate is the input scaled by $\rho/(1+\rho)$, by~\eqref{eq_shrinkage}. 
Hence, it keeps the input where $\rho \gg 1$ and suppresses it where $\rho \ll 1$.
The network must therefore tell, at each pixel, how much of the input is signal.
The image after CC cannot reveal the SNR as the summation process loses a lot of information. 
A weak echo and noise of the same amplitude are the same.
However, the information of DAS images before summation is much richer: an echo is coherent across receive elements and across insonifications whereas the noise is not~\cite{mallart_van_1991, li_angular_2017}.

We therefore give the network the DAS images before summation.
Its input is the set of single-insonification images of the group, $\vec{u}(\mathcal{S}) = \{\hat{\vec{x}}_{\{\theta\}}\}_{\theta \in \mathcal{S}}$, or, optionally, their images on $E$ receive sub-apertures, $\vec{u}(\mathcal{S}) = \{\hat{\vec{x}}_{\{\theta\}, e}\}_{\theta \in \mathcal{S},\, e \in \{1, \ldots, E\}}$.
The single-insonification images average to the group image, and the sub-aperture images of an insonification sum to its image, so $\hat{\vec{x}}_{\mathcal{S}}$ is a fixed linear function of $\vec{u}(\mathcal{S})$.
The MMSE estimate conditioned on $\vec{u}(\mathcal{S})$ is therefore never worse than the one conditioned on $\hat{\vec{x}}_{\mathcal{S}}$, and it is better wherever $\vec{u}(\mathcal{S})$ reveals $\rho$.
Only the input changes, and the analysis of Sections~\ref{subsec_n2i} and~\ref{subsec_power_net} holds with $\hat{\vec{x}}_j$ replaced by $\vec{u}(\mathcal{S}_j)$.

Finally, the network should not be biased by the absolute brightness of the image.
Hence, we make it exactly scale-equivariant, so that $\fun{f}_{\vec{\psi}}(a\,\vec{u}) = a\, \fun{f}_{\vec{\psi}}(\vec{u})$ for $a > 0$, and the outputs of the power network scale by $a^2$.

\section{Experimental Setup}
\label{sec_exp_setup}

\subsection{Dataset}
\label{subsec_data}
We use the EPFL UFUS 9-LD dataset~\cite{vinals_deep_2026}.
The data were acquired with a GE \NineLD linear array (\num{192} elements, \SI{0.23}{\milli\meter} pitch, \SI{5.3}{\mega\hertz}) on a Verasonics scanner.
The sequence $\Theta$ holds $N = 87$ PWs, steered from \ang{-16.3} to \ang{16.3} in steps of \ang{0.38}.
They are fired in an order that alternates signs, from the widest angle inwards.
Per-channel raw data are radio-frequency data sampled at \SI{20.8}{\mega\hertz}.
The \invivo part covers nine volunteers.
The in-vitro part covers two sections of a CIRS 054GS phantom, one of homogeneous speckle and one with an anechoic cyst, a \SI{-6}{\decibel} hypoechoic cyst and point targets.
We use a subject-level split, so that no volunteer appears in more than one set, and split the phantom by section in the same way.
Training uses volunteers 001, 003, 004 and 007 and the homogeneous section (3452 frames).
Validation and checkpoint selection use volunteer 005 (453 frames).
Testing uses volunteers 002, 006 and 008 (2272 frames) and the cyst section (1034 frames), which are never used for training or model selection.

To test generalization to another probe, we use the EPFL UFUS 11L-D dataset~\cite{vinals_multi-anatomical_2026}.
Its probe has \num{192} elements and a \SI{0.2}{\milli\meter} pitch, its echoes are centered at \SI{6.1}{\mega\hertz}, and its sequence holds 105 PWs over $\pm\ang{16.1}$.
The input is the three insonifications nearest to $\{-10^\circ, 0^\circ, +10^\circ\}$, and the reference is the CC of the other 102.
We test on the test volunteers of the dataset (005, 008 and 017, with 40 frames per volunteer and region, \ie 360 frames) and on 38 frames of a CIRS 054GS phantom.

\subsection{Insonification Groups}
\label{subsec_groups}
We deploy an acquisition of three PWs, as a trade-off between resolution and contrast.
The admissible groups are the subsets of three angles that span the \ang{\pm 16.3} aperture.
With the insonifications sorted by steering angle, the 87 PWs are partitioned once into $K = 29$ interleaved groups of three, $\mathcal{S}_k = \{\theta_k, \theta_{k+K}, \theta_{k+2K}\}$, so that each group spans the aperture.
At each training step, one group is drawn at random as the input, and the other 84 insonifications form the target.
We kept this fixed partition.
The training-budget study uses a single fixed group where stated.
Each insonification is beamformed once with the DAS operator of DeepInverse~\cite{tachella_deepinverse_2025} ($f$-number \num{1.5}, Hann receive apodization, $c = \SI{1540}{\meter\per\second}$).
The field of view spans \SIrange{2}{70}{\milli\meter} in depth and \SI{\pm 18}{\milli\meter} laterally.
The images are demodulated to complex baseband, sampled axially at half the wavelength~$\wavelength$, and stored.
Frames are scaled so that the envelope of their compound has unit root-mean-square~(RMS) value.
For the sub-aperture input, each insonification is also beamformed into $E = 4$ contiguous sub-apertures of \num{48} elements, each with its share of the Hann window.

\subsection{Networks and Training}
\label{subsec_training}
We use DRUNet~\cite{zhang_plug-and-play_2022} as backbone, for its results in image restoration and inverse problems, and because it is available in DeepInverse.
It has four scales of \numrange{32}{256} channels, two residual blocks per scale, bias-free layers and \num{4.25} million parameters.
Its noise-level map is kept constant.
Only its first convolution is adapted to the input of Section~\ref{subsec_multitx_network}.
It takes two channels for the group image (in-phase and quadrature components), six for the three single-insonification images, and \num{24} with their sub-aperture images.
The channels are ordered by angle and, within an insonification, by sub-aperture position.
Scale equivariance~(Section~\ref{subsec_multitx_network}) is enforced by dividing the input by the RMS value of the group image and multiplying the output back.
Training minimizes~\eqref{eq_n2i_empirical} with Adam at a learning rate of $10^{-3}$ and cosine annealing over \num{100} epochs.
Gradients are clipped at \num{1}, and batches hold eight frames.
Augmentation combines a lateral flip with a random depth-gain curve of \SI{\pm 10}{\decibel} at five depths.
The flip mirrors the probe and reverses both channel orders.
The gain curve is the same for input and target, so that brightness at a given depth cannot stand in for tissue versus noise.
We keep the checkpoint with the lowest validation loss, without early stopping.
The power network of Section~\ref{subsec_power_net} is initialized from the best checkpoint of the multi-insonification N2I network of the same seed, with its last convolution set to zero.
All layers are fine-tuned for \num{20} epochs at a learning rate of $10^{-4}$, skipping steps with loss spikes.
For its targets, the 87 insonifications, sorted by angle, are dealt alternately into two halves.
Removing the input group leaves two interleaved halves of 41 to 43 insonifications.
We train three seeds (0 to 2) of the N2I networks with the multi-insonification and sub-aperture inputs, and of the supervised baseline (Sup.\ in the tables), which differs only in its target which is the full compound~\cite{gasse_high-quality_2017, perdios_cnn-based_2022}.
All code is built on DeepInverse and runs on one \SI{8}{\giga\byte} NVIDIA RTX~2070 GPU.

\subsection{Ablations}
\label{subsec_ablations}
Each ablation changes one component of the configuration described in Section~\ref{subsec_training} and leaves the rest unchanged.

\paragraph{Input representation}
We compare the three inputs of Section~\ref{subsec_multitx_network}: the group image, the single-insonification images, and their receive sub-aperture images.
The tables refer to them as the group, multi-insonification~(multi-ins.) and sub-aperture~(sub-ap.) inputs.
The networks are trained on the same frames, so that any difference comes from the input alone.

\paragraph{Training budget}
To emulate systems that acquire fewer than 87 insonifications, we restrict the sequence to $N \in \{6, 9, 15, 29, 87\}$ PWs evenly spaced over the angular range, and the network never sees the others.
For each $N$, we train the N2I network and two supervised networks.
The first draws its input groups at random from $\mathcal{G}$.
The second always uses the same input group, and is trained with and without this group in its target, which isolates the bias analyzed in Section~\ref{subsec_n2i}.

\paragraph{Backbone}
We replace DRUNet by a U-Net~\cite{navab_u-net_2015}, a residual U-Net, an attention-gated residual U-Net and a mixed-scale dense network~(MS-D)~\cite{pelt_mixed-scale_2018}.
Each is trained with the N2I loss and evaluated on one test volunteer.

\subsection{Evaluation Metrics}
\label{subsec_evaluation}
All metrics are computed on the test volunteers and on the held-out phantom section.
Images are normalized to the same RMS amplitude and displayed with a \SI{60}{\decibel} dynamic range.
The reference is the compound of the 84 insonifications that the network does not see, $\hat{\vec{x}}_{\Theta \setminus \mathcal{S}}$.
Its noise is independent of the input.
The full compound, in contrast, contains the input, and scoring against it would favor supervised training.
Against this reference, we report the peak signal-to-noise ratio~(PSNR) and the structural similarity index~(SSIM).
On the carotid, we report the generalized contrast-to-noise ratio~(gCNR)~\cite{rodriguez-molares_generalized_2020}, the contrast-to-noise ratio~(CNR) and the tissue-to-clutter ratio~(TCR) between lumen and tissue regions.
Darkening the lumen alone can raise these metrics.
We therefore report the lumen and tissue power levels relative to those of CC on the same frame, $\Delta_{\mathrm{L}}$ and $\Delta_{\mathrm{T}}$.
On the phantom, the contrast ratio~(CR) of each cyst is $20 \log_{10}(\mu_{\mathrm{in}} / \mu_{\mathrm{bg}})$, where $\mu_{\mathrm{in}}$ and $\mu_{\mathrm{bg}}$ are the mean envelopes inside the cyst and in its background.
The inside is a disk of 0.75 times the cyst radius, and the background is the annulus between 1.4 and 1.9 times this radius.
The gCNR of each cyst is computed on the same two regions.
Resolution is the axial and lateral full width at half maximum~(FWHM) on the wire targets.
We also measure the dark area, \ie the fraction of pixels darker than CC by more than \SI{3}{\decibel}.
The local power of both images is first smoothed by the window $G_\sigma$ of Section~\ref{subsec_power_net} and normalized to its median over the image.
Carotid metrics use 69 frames, with the volunteers weighted equally.
Phantom metrics use 41 cyst frames, 457 point-target frames and 1034 frames of homogeneous speckle.
We compare two methods by their difference on the same frames, with a 95\% percentile bootstrap interval.
Since consecutive frames are correlated, the carotid frames are resampled within each volunteer, and the consecutive \invivo and phantom frames in blocks of 20 and 10 frames.
For networks trained with three seeds, the difference is averaged over the seeds frame by frame, and we also give the range of the single-seed differences, which reflects retraining.
With three test volunteers, these intervals describe the variability across the frames of these volunteers, not across subjects.
Table~S5 of the supplementary material gives these paired differences for the comparisons of Tables~\ref{tab_contrast}, \ref{tab_phantom} and~\ref{tab_depth} to~\ref{tab_backbone}.

\section{Results}
\label{sec_results}

\subsection{Comparison With Existing Methods}
\label{subsec_res_main}
\begin{figure*}[!htb]
	\centering
	\includegraphics[width=\textwidth]{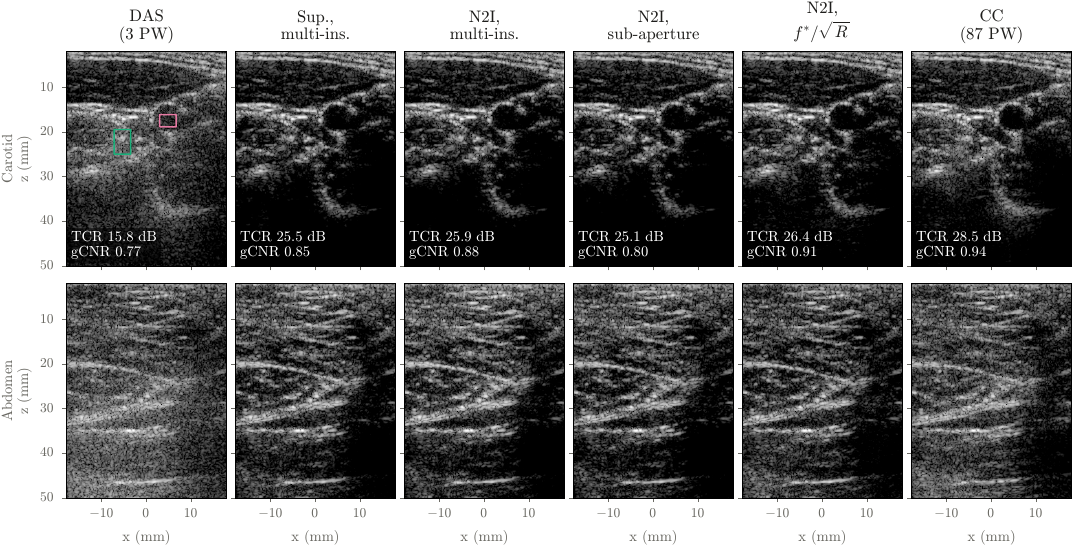}
	\caption{B-mode images of two test volunteers: carotid of volunteer 008
		(top, frame 18129) and abdomen of volunteer 002 (bottom, frame 9368).
		From left to right: DAS of the three-insonification input
		$\{-10^\circ, 0^\circ, +10^\circ\}$, supervised and N2I networks with the
		multi-insonification input, N2I network with the sub-aperture input
		(Section~\ref{subsec_multitx_network}), unbiased image $\fun{f}^\star / \sqrt{R}$ of the
		multi-insonification N2I network (Section~\ref{subsec_power_net}), and CC of the 87 insonifications.
		Carotid boxes: lumen and tissue regions of Table~\ref{tab_contrast}. The TCR
		and gCNR values are those of this frame. All images share a
		\SI{60}{\decibel} dynamic range.}
	\label{fig_invivo}
\end{figure*}

\begin{figure*}[!htb]
	\centering
	\includegraphics[width=\textwidth]{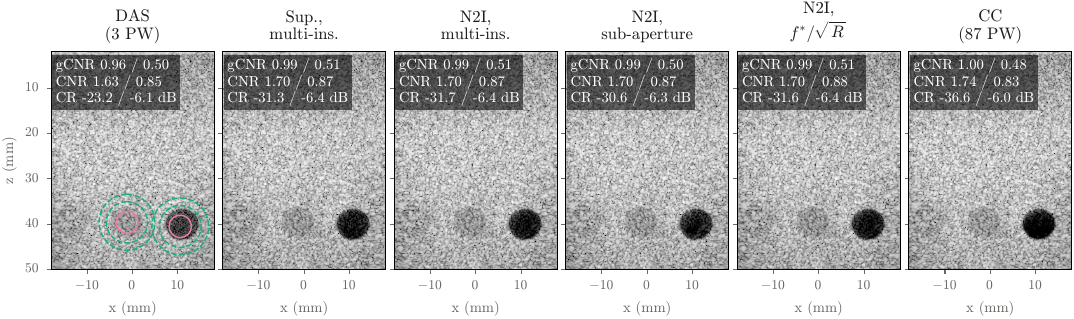}
	\caption{Held-out phantom section (CIRS 054GS, frame 2162), same layout as
		Fig.~\ref{fig_invivo}. Pink: anechoic (right) and \SI{-6}{\decibel}
		(left) cysts. Dashed green: background annuli used for the CR and gCNR
		(Table~\ref{tab_phantom}). Dynamic range \SI{60}{\decibel}.}
	\label{fig_phantom}
\end{figure*}

We first compare the proposed approach, N2I with the multi-insonification input, with three alternatives: DAS with three PWs, coherence-factor-weighted DAS~(CF-DAS)~\cite{mallart_adaptive_1994}, and the same network trained with supervision against the full compound.
We also evaluate the power-corrected image $\fun{f}^\star/\sqrt{R}$ of Section~\ref{subsec_power_net}, which restores the signal power of N2I.
CC of the 87 insonifications serves as reference.

Table~\ref{tab_contrast} gives the contrast between the lumen and the surrounding tissue in carotid regions of interest~(ROIs).
Besides the gCNR, TCR and CNR, it gives the power levels of the lumen ($\Delta_{\mathrm{L}}$) and of the tissue ($\Delta_{\mathrm{T}}$) relative to CC.
It also gives the PSNR and SSIM, computed on all carotid test frames against the reference.
Table~\ref{tab_phantom} gives, on the phantom, the gCNR and CR of the anechoic and \SI{-6}{\decibel} cysts, the lateral FWHM and the dark area.
Figs.~\ref{fig_invivo} and~\ref{fig_phantom} show the corresponding images.

In vivo, N2I raises the PSNR of DAS from \SI{35.73}{\decibel} to \SI{37.73}{\decibel} and its SSIM from 0.417 to 0.667.
It also raises the gCNR from 0.722 to 0.838 and the TCR from \SI{17.3}{\decibel} to \SI{26.0}{\decibel}.
The lumen ends up \SI{2.0}{\decibel} below CC and the tissue \SI{1.2}{\decibel} below it.
Because the lumen then lies below the noise floor of the target, the TCR of N2I exceeds that of CC (\SI{25.2}{\decibel}), while its gCNR stays below (0.884).
CF-DAS gains much less.
It raises the TCR of DAS only to \SI{19.0}{\decibel}, and it lowers the gCNR to 0.539 and the PSNR to \SI{35.04}{\decibel}.
It also darkens the tissue along with the lumen ($\Delta_{\mathrm{T}}$ from \SI{+1.1}{\decibel} to \SI{-2.3}{\decibel}), and its gain in TCR thus comes with a loss of tissue signal.
Supervised training reaches the same PSNR as N2I within \SI{0.04}{\decibel} and the same SSIM within 0.004.
Computed against a noisy reference, these metrics do not separate the two training strategies, but the contrast metrics do.
N2I has a higher gCNR (0.838 versus 0.828) and a higher TCR (\SI{26.0}{\decibel} versus \SI{25.2}{\decibel}).
The paired differences are $+0.009$ [0.003, 0.016] in gCNR and \SI{+0.84}{\decibel} [0.61, 1.07] in TCR, and both are positive for each of the three seeds.
The difference lies in the lumen, which supervised training leaves only \SI{1.1}{\decibel} below CC, while both keep the tissue at the same level.
The power correction brings N2I back to the level of CC, at a small cost in contrast.
The tissue rises from \SI{-1.2}{\decibel} to \SI{0.0}{\decibel} relative to CC, and the lumen from \SI{-2.0}{\decibel} to \SI{+0.4}{\decibel}.
The TCR drops to \SI{24.8}{\decibel} and the gCNR to 0.824.
The PSNR falls by \SI{2.0}{\decibel}, slightly below that of DAS, because the correction moves the image away from the MMSE estimate.
The SSIM decreases only from 0.667 to 0.656.
In short, the corrected image trades some contrast for the correct power level, which is what B-mode display and power-based measurements need.

\begin{table}[!h]
	\centering
	\caption{Contrast on the Carotid ROIs, and PSNR and SSIM on the Carotid Test Frames Against the Held-Out Reference.}
	\label{tab_contrast}
	\footnotesize
	\setlength{\tabcolsep}{2.5pt}
	\begin{tabular}{@{}lccccccc@{}}
		\toprule
		Method & gCNR & TCR & CNR & $\Delta_{\mathrm{L}}$ & $\Delta_{\mathrm{T}}$ & PSNR & SSIM \\
		& & (dB) & & (dB) & (dB) & (dB) & \\
		\midrule
		DAS (3 PW)        & 0.722 & 17.3 & 0.88 & $+9.0$ & $+1.1$ & 35.73 & 0.417 \\
		CF-DAS (3 PW)     & 0.539 & 19.0 & 0.66 & $+3.9$ & $-2.3$ & 35.04 & 0.456 \\
		Sup., multi-ins.  & 0.828 & 25.2 & 0.90 & $-1.1$ & $-1.2$ & 37.77 & 0.671 \\
		N2I, multi-ins.   & 0.838 & 26.0 & 0.90 & $-2.0$ & $-1.2$ & 37.73 & 0.667 \\
		N2I + power       & 0.824 & 24.8 & 0.90 & $+0.4$ & $0.0$ & 35.70 & 0.656 \\
		CC (87 PW)        & 0.884 & 25.2 & 1.01 & 0 & 0 & -- & -- \\
		\bottomrule
	\end{tabular}
\end{table}

On the phantom, N2I raises the anechoic gCNR of DAS from 0.929 to 0.965 and its CR from \SI{-21.4}{\decibel} to \SI{-29.4}{\decibel}, \SI{3.8}{\decibel} short of CC.
Its lateral FWHM equals that of DAS and CC, and the axial FWHM is 0.50 to \SI{0.52}{\milli\meter} for all methods.
The gain in contrast comes without blurring.
N2I darkens \SI{1.6}{\percent} of the homogeneous background.
It does not change the detectability of the \SI{-6}{\decibel} cyst (gCNR 0.46), and neither does compounding.
This detectability is limited by speckle, which N2I treats as signal.
CF-DAS gains less anechoic CR (\SI{-25.1}{\decibel}), lowers the gCNR of both cysts and darkens \SI{3.5}{\percent} of the background, although its FWHM is narrower (\SI{0.78}{\milli\meter}).
Supervised training performs like N2I, with CRs within \SI{0.2}{\decibel}, the same gCNR on both cysts and \SI{1.5}{\percent} of dark area.
The paired intervals of the CR and gCNR differences all include zero.
The power correction barely changes the anechoic CR (\SI{0.4}{\decibel} weaker) and the lateral FWHM, and lowers the dark area from \SI{1.6}{\percent} to \SI{0.6}{\percent}.
Part of this decrease may follow by construction, since $R$ restores the local power at the scale at which the dark area is measured.

Overall, N2I matches or exceeds supervised training on every metric without a reference, and improves on DAS and CF-DAS in contrast without losing resolution.
It remains below CC in gCNR and CR.
Its advantage over supervision lies in the power level of the lumen, and Section~\ref{subsec_res_budget} explains where it comes from.

\begin{table}[!h]
	\centering
	\caption{Results on the Held-Out Phantom.}
	\label{tab_phantom}
	\footnotesize
	\setlength{\tabcolsep}{3pt}
	\begin{tabular}{@{}lcccccc@{}}
		\toprule
		& \multicolumn{2}{c}{Anechoic} & \multicolumn{2}{c}{Hypoechoic} & FWHM & Dark \\
		\cmidrule(lr){2-3}\cmidrule(lr){4-5}
		Method & gCNR & CR (dB) & gCNR & CR (dB) & (mm) & (\%) \\
		\midrule
		DAS (3 PW)       & 0.929 & $-21.4$ & 0.454 & $-5.8$ & 0.92 & 0.06 \\
		CF-DAS (3 PW)    & 0.805 & $-25.1$ & 0.357 & $-6.0$ & 0.78 & 3.5 \\
		Sup., multi-ins. & 0.965 & $-29.6$ & 0.461 & $-6.2$ & 0.92 & 1.5 \\
		N2I, multi-ins.  & 0.965 & $-29.4$ & 0.460 & $-6.1$ & 0.92 & 1.6 \\
		N2I + power      & 0.963 & $-29.0$ & 0.461 & $-6.1$ & 0.91 & 0.63 \\
		CC (87 PW)       & 0.973 & $-33.2$ & 0.457 & $-5.8$ & 0.91 & -- \\
		\bottomrule
	\end{tabular}
\end{table}

\subsection{Supervision Bias and Training Budget}
\label{subsec_res_budget}

Under the Gaussian model of Section~\ref{subsec_n2i}, \eqref{eq_sup_diff} and~\eqref{eq_shrinkage} predict that the supervised network is brighter than N2I by a factor $1 + \alpha/\rho$ in amplitude.
The difference should be largest in the vessel lumen, where $\rho \ll 1$, and on short training sequences, where $\alpha$ is large.
In tissue, where $\rho \gg 1$, the two networks should agree.

Table~\ref{tab_budget} gives the carotid TCR of N2I and supervised networks trained on sequences of $N = 6$ to 87 insonifications.
They take the group image as input, and the last row repeats $N = 87$ with the multi-insonification input.
The fraction of the supervised target made of the input is $\alpha = 3/N$.
The column Pred.\ is the TCR of an image predicted from the trained N2I network and the input, $\alpha\, \hat{\vec{x}}_j + (1-\alpha)\, \fun{f}^\star(\hat{\vec{x}}_j)$.
The column Fixed isolates the effect of the input in the target.
For it, two supervised networks are trained with the same input group at every step.
The first uses the full compound as target, the second the compound of the other insonifications, which excludes the input.
Fixed is the TCR of the second minus that of the first.

N2I has a higher TCR than supervision at every $N$ and for every seed.
The gap shrinks from \SI{2.2}{\decibel} at $N = 6$ to \SI{0.4}{\decibel} at $N = 87$, as $\alpha$ decreases.
Pred.\ lies within \SI{0.2}{\decibel} of the supervised network at every $N$ and with both inputs, so the input in the target explains the whole gap.
The last column confirms it: removing the input from the target raises the TCR by \SI{2.1}{\decibel} at $N = 6$, \SI{0.5}{\decibel} at $N = 15$ and \SI{0.6}{\decibel} at $N = 87$.

These experiments confirm the model. Because its target contains the input, supervision against the full compound costs up to \SI{2.2}{\decibel} of TCR on short sequences.

\begin{table}[!h]
	\centering
	\caption{Carotid TCR (\si{\decibel}) Versus the Training Budget $N$.}
	\label{tab_budget}
	\footnotesize
	\setlength{\tabcolsep}{3pt}
	\begin{tabular}{@{}lccccccc@{}}
		\toprule
		$N$ & $\alpha$ & N2I & Pred. & Sup. & \begin{tabular}[b]{@{}c@{}}N2I $-$\\Pred.\end{tabular} & \begin{tabular}[b]{@{}c@{}}N2I $-$\\Sup.\end{tabular} & Fixed \\
		\midrule
		6   & 0.50 & 20.9 & 18.8 & 18.7 & $+2.1$ & $+2.2$ [1.5, 2.6] & $+2.1$ \\
		9   & 0.33 & 21.4 & 19.6 & 19.5 & $+1.8$ & $+1.9$ [1.5, 2.1] & -- \\
		15  & 0.20 & 22.2 & 20.7 & 20.8 & $+1.5$ & $+1.4$ [0.9, 2.1] & $+0.5$ \\
		29  & 0.10 & 23.5 & 22.4 & 22.3 & $+1.2$ & $+1.3$ [0.8, 1.7] & -- \\
		87  & 0.034 & 23.2 & 22.8 & 22.8 & $+0.4$ & $+0.4$ [0.1, 1.0] & $+0.6$ \\
		\midrule
		87, multi-ins. & 0.034 & 26.0 & 25.4 & 25.2 & $+0.6$ & $+0.8$ [0.5, 1.1] & -- \\
		\bottomrule
	\end{tabular}
\end{table}

\subsection{Power Underestimation With Depth}
\label{subsec_res_depth}
Section~\ref{subsec_power_net} predicts that N2I underestimates the signal power where the local SNR is low.
Since attenuation lowers the SNR with depth, this underestimation should grow with depth.
We test this with Table~\ref{tab_depth}, which gives the mean power against depth on the \invivo test frames, relative to CC, for N2I with the multi-insonification input.
At each depth, the Gaussian model of Section~\ref{subsec_n2i} gives the SNR from the mean powers of DAS and CC.
Injected in~\eqref{eq_shrinkage}, this SNR predicts the mean power of N2I from that of DAS~(Pred.\ in Table~\ref{tab_depth}).

The predicted and measured levels agree within \SI{0.5}{\decibel} down to \SI{40}{\milli\meter}, and within \SI{1.6}{\decibel} at all depths.
Beyond \SI{40}{\milli\meter}, the output is 5 to \SI{10}{\decibel} below CC, a loss that neither the PSNR, the ROI metrics nor the validation loss detect.
The power correction brings the image within \SI{1.5}{\decibel} of CC at all depths (last column).

\begin{table}[!htb]
	\centering
	\caption{Mean Power Against Depth on the In-Vivo Test Frames, in dB Relative to CC.}
	\label{tab_depth}
	\footnotesize
	\setlength{\tabcolsep}{4pt}
	\begin{tabular}{@{}lcccc@{}}
		\toprule
		Depth (mm) & DAS (3 PW) & Pred. & N2I, $\fun{f}^\star$ & Corrected, $\fun{f}^\star/\sqrt{R}$ \\
		\midrule
		0--10  & $+0.3$ & $-0.3$ & $-0.4$  & $+0.5$ \\
		10--20 & $+1.1$ & $-1.1$ & $-0.8$  & $+0.6$ \\
		20--30 & $+2.4$ & $-2.4$ & $-2.0$  & $+0.3$ \\
		30--40 & $+4.1$ & $-4.1$ & $-3.7$  & $-0.2$ \\
		40--50 & $+7.4$ & $-7.4$ & $-8.2$  & $-1.2$ \\
		50--60 & $+8.7$ & $-8.7$ & $-10.0$ & $-1.5$ \\
		60--70 & $+6.5$ & $-6.5$ & $-4.9$  & $-0.8$ \\
		\bottomrule
	\end{tabular}
\end{table}

\subsection{Input Representation}
\label{subsec_res_input}
Section~\ref{subsec_multitx_network} argues that the coherence across the single-insonification images reveals the local SNR, which the group image hides.
A better estimate of $\rho$ should have two effects.
Where there is no signal, the network removes more noise, which raises the contrast.
Where there is signal, it keeps more of it, so the tissue is darkened less.

Table~\ref{tab_input} compares N2I networks that differ only in their input.
It gives the gCNR and TCR on the carotid ROIs, the lumen and tissue levels relative to CC, the PSNR gain over the multi-insonification network, and the dark area on 105 phantom frames.

The results agree with both predictions.
With the three insonifications as separate channels rather than the group image, the gCNR rises from 0.780 to 0.838 and the TCR from \SI{23.2}{\decibel} to \SI{26.0}{\decibel}.
The gain lies where $\rho$ is low.
The lumen, which holds no signal, goes from \SI{0.5}{\decibel} above CC to \SI{2.0}{\decibel} below it, while the tissue moves only from \SI{-1.5}{\decibel} to \SI{-1.2}{\decibel}.
On the held-out phantom, the group-image networks darken \SI{6.64}{\percent} of the homogeneous background, against \SI{1.50}{\percent} with the multi-insonification input.
Without the coherence, they misjudge $\rho$ in fully developed speckle.
The PSNR barely changes (\SI{0.05}{\decibel}), since the lumen covers a small part of the image.

The coherence across receive elements also reveals $\rho$~\cite{mallart_van_1991}, and splitting the aperture could help further.
With four receive sub-apertures per insonification (12 channels), the PSNR rises by \SI{0.25}{\decibel} over the multi-insonification network, but the contrast does not improve.
The gCNR is 0.832 against 0.838, and the TCR \SI{25.7}{\decibel} against \SI{26.0}{\decibel}.
The lumen is \SI{0.4}{\decibel} brighter, the tissue nearly unchanged, and the dark area on the phantom stays at \SI{1.5}{\percent}.
The finer split lowers the noise, but three insonifications already reveal most of what the network uses about $\rho$.

\begin{table}[!h]
	\centering
	\caption{Effect of the Input on N2I. Carotid Metrics, Lumen and Tissue Levels Relative to CC, PSNR Gain Over the Multi-Insonification Network, and Percentage of Dark Area.}
	\label{tab_input}
	\footnotesize
	\setlength{\tabcolsep}{3pt}
	\begin{tabular}{@{}lcccccc@{}}
		\toprule
		Input & gCNR & TCR & $\Delta_{\mathrm{L}}$ & $\Delta_{\mathrm{T}}$
		& $\Delta$PSNR & Dark \\
		&      & (dB) & (dB) & (dB) & (dB) & (\%) \\
		\midrule
		DAS (3 PW) & 0.722 & 17.3 & $+9.0$ & $+1.1$ & --      & --   \\
		Group      & 0.780 & 23.2 & $+0.5$ & $-1.5$ & $-0.05$ & 6.64 \\
		Multi-ins. & 0.838 & 26.0 & $-2.0$ & $-1.2$ & 0       & 1.50 \\
		Sub-ap.    & 0.832 & 25.7 & $-1.6$ & $-1.1$ & $+0.25$ & 1.47 \\
		CC (87 PW) & 0.884 & 25.2 & 0      & 0      & --      & --   \\
		\bottomrule
	\end{tabular}
\end{table}

\subsection{Transfer to the GE 11L-D Probe}
\label{subsec_res_generalization}
We now test the networks trained on the 9L-D, without retraining, on another imaging configuration.
The 11L-D experiment differs from the 9L-D one in pitch, center frequency, UFUS sequence and volunteers.

Table~\ref{tab_ge11ld} compares five images, all beamformed on the pixel grid of the 9L-D.
DAS uses the three PWs nearest to $\{-10^\circ, 0^\circ, +10^\circ\}$, and CC the other 102 PWs.
The three other images are obtained from the same input without retraining: N2I with the multi-insonification input, its power-corrected image, and N2I with the sub-aperture input.
In vivo, the table gives the PSNR gain over DAS on 360 test frames of three volunteers, and the TCR and gCNR on 26 carotid frames of the same volunteers.
It also gives the mean power at 40 to \SI{60}{\milli\meter} relative to CC (Deep).
On 38 frames of the CIRS 054GS phantom, it gives the CR of three anechoic inclusions and the median lateral FWHM of 15 wire targets.
The phantom gCNR (0.96 for DAS, 0.98 to 0.99 for the other images) and the axial FWHM (\SI{0.46}{\milli\meter} for all) are reported in the text only.

Without retraining, N2I raises the \invivo PSNR of DAS by \SI{2.6}{\decibel}, the TCR from \SI{22.8}{\decibel} to \SI{29.7}{\decibel} and the gCNR from 0.799 to 0.831.
On the phantom, the anechoic CR goes from \SI{-22.3}{\decibel} to \SI{-28.9}{\decibel}.
The axial and lateral FWHM equal those of DAS, and the lateral FWHM is only \SI{0.01}{\milli\meter} above that of CC.
N2I remains below CC, with a gCNR 0.04 lower and a CR \SI{6.4}{\decibel} higher.
Its TCR exceeds that of CC (\SI{29.1}{\decibel}), but, as on the 9L-D, partly because of a darker lumen.
It closes about half of the gCNR gap between DAS and CC, against about \SI{70}{\percent} on the 9L-D.
The sub-aperture input again gives a higher PSNR gain (\SI{2.8}{\decibel}) at a similar contrast.

N2I also underestimates the signal power in deep tissue.
At 40 to \SI{60}{\milli\meter}, DAS lies 8.1 to \SI{9.6}{\decibel} above CC, and the input is mostly noise.
The outputs lie 7.7 to \SI{8.8}{\decibel} below CC, within \SI{2}{\decibel} of the levels predicted from DAS as in Section~\ref{subsec_res_depth}.

The power network trained on the 9L-D corrects most of this underestimation.
At 40 to \SI{60}{\milli\meter}, the corrected image lies within \SI{1}{\decibel} of CC, and the \invivo dark area falls from \SI{32}{\percent} to \SI{7}{\percent}.
Near the surface, however, it overshoots, and the corrected image is 2.2 to \SI{2.5}{\decibel} brighter than CC.
As on the 9L-D, the correction slightly lowers the contrast (paired on seed 1, TCR \SI{-0.3}{\decibel} and gCNR $-0.021$) and leaves the phantom unchanged.
The PSNR drops from \SI{2.6}{\decibel} above DAS to \SI{2.2}{\decibel} below it, since the correction moves the image away from the MMSE estimate.

To sum up, the networks transfer to a second probe without retraining, but the power network would need fine-tuning to remove the overshoot near the surface.

\begin{table}[!h]
	\centering
	\caption{Transfer to the GE 11L-D Without Retraining. ZS: Zero-Shot, Mean Over Three Seeds. + Power: $\fun{f}^\star/\sqrt{R}$ With the Power Network of the 9L-D. Deep: Power at 40 to \SI{60}{\milli\meter} Relative to CC.}
	\label{tab_ge11ld}
	\footnotesize
	\setlength{\tabcolsep}{3pt}
	\begin{tabular}{@{}lcccccc@{}}
		\toprule
		& \multicolumn{4}{c}{In vivo} & \multicolumn{2}{c}{Phantom} \\
		\cmidrule(lr){2-5} \cmidrule(l){6-7}
		Method & $\Delta$PSNR & TCR & gCNR & Deep & CR & FWHM \\
		\midrule
		DAS (3 PW)               & --      & 22.8 & 0.799 & $+8.8$ & $-22.3$ & 0.41 \\
		Multi-ins., ZS           & 2.60    & 29.7 & 0.831 & $-7.8$ & $-28.9$ & 0.41 \\
		Multi-ins., ZS + power   & $-2.15$ & 29.5 & 0.816 & $-0.8$ & $-28.8$ & 0.41 \\
		Sub-ap., ZS              & 2.76    & 29.1 & 0.826 & $-8.6$ & $-29.0$ & 0.41 \\
		CC (105 PW)              & --      & 29.1 & 0.867 & 0      & $-35.4$ & 0.39 \\
		\bottomrule
	\end{tabular}
\end{table}

\subsection{Backbone and Runtime}
\label{subsec_res_backbone}
Table~\ref{tab_backbone} compares five backbones trained with N2I and the multi-insonification input.
The gCNR and TCR are measured on the carotid ROIs of the 69 test frames.
The inference time is the median over 1000 timed passes of the network on one frame, after 50 warm-up passes, in single precision on an NVIDIA GeForce RTX 2070.
Image quality depends only slightly on the backbone.
The four U-Net-type backbones reach a gCNR of 0.83 to 0.85 and a TCR of \SIrange{25.7}{27.2}{\decibel}.
On the same frames, the U-Net and the residual U-Net exceed DRUNet by 0.02 in gCNR and by 1.5 and \SI{1.2}{\decibel} in TCR, and the attention-gated residual U-Net matches it.
These differences are of the order of the spread between three DRUNet seeds (gCNR 0.832 to 0.846, TCR 25.7 to \SI{26.5}{\decibel}), and most of the gain in TCR comes from a darker lumen (\SI{-1.8}{\decibel} and \SI{-1.1}{\decibel} relative to DRUNet).
The plain U-Net reaches at least the same quality with half the parameters and a \SI{30}{\percent} shorter inference time.
MS-D, with only \num{50000} parameters, gives lower quality (gCNR 0.783, TCR \SI{23.4}{\decibel}), and it is the slowest despite its few operations.
All other networks process a frame in \SIrange{7.5}{14.9}{\milli\second} on a consumer desktop GPU, fast enough for real-time display at \num{25} frames per second.
For the U-Net-type backbones, the multi-insonification input adds less than \SI{0.4}{\milli\second} to the group image, since only the first convolution changes.
MS-D, whose layers all receive the input, takes \SI{6}{\milli\second} longer.

\begin{table}[!t]
	\centering
	\caption{Backbones With the Multi-Insonification Input.}
	\label{tab_backbone}
	\footnotesize
	\setlength{\tabcolsep}{4pt}
	\begin{tabular}{@{}lccccc@{}}
		\toprule
		Backbone & \begin{tabular}[b]{@{}c@{}}Params\\(M)\end{tabular} & GFLOPs & \begin{tabular}[b]{@{}c@{}}Inference\\(ms)\end{tabular} & gCNR & \begin{tabular}[b]{@{}c@{}}TCR\\(dB)\end{tabular} \\
		\midrule
		DRUNet          & 4.25 & 67.1 & 10.9 & 0.832 & 25.7 \\
		U-Net           & 2.14 & 46.9 &  7.5 & 0.852 & 27.2 \\
		Res. U-Net      & 8.99 & 64.2 & 13.7 & 0.854 & 26.8 \\
		Att. Res. U-Net & 9.08 & 65.2 & 14.9 & 0.834 & 25.8 \\
		MS-D            & 0.05 & 12.3 & 85.2 & 0.783 & 23.4 \\
		\bottomrule
	\end{tabular}
\end{table}

\section{Discussion}
\label{sec_discussion}

The comparison between supervised and self-supervised training highlights the effect of the target on the learned estimator.
Trained on the same data, input, network and protocol, the N2I and supervised networks differ mainly in low SNR regions.
This difference is small with 87 insonifications and increases as the sequence becomes shorter, as predicted by the input weight \(\alpha\) in the supervised target (Section~\ref{subsec_res_budget}).
For sequences of 15 to 29 PWs, the full compound contains 10 to 20~\si{\percent} of the three-PW input.
Supervised training therefore retains a fraction of the input noise, whereas N2I avoids this bias by using disjoint groups.

Both training strategies share a limitation.
They estimate a conditional mean and lose the signal power associated with variations around this mean (Section~\ref{subsec_power_net}).
This loss increases as the local SNR decreases, so the reconstructed brightness depends on both the reflectivity and the SNR.
In the carotid lumen, where no signal is present, this shrinkage is beneficial as it suppresses noise and brings the lumen closer to its expected level.
However, in deep tissue, it removes part of the signal and darkens the image.
This behavior explains why the TCR of N2I may exceed that of the full compound (\SI{26.0}{\decibel} against \SI{25.2}{\decibel} \invivo, \SI{29.7}{\decibel} against \SI{29.1}{\decibel} on the 11L-D), while its gCNR remains lower.
The darker lumen inflates the TCR and the gCNR remains the more reliable measure of contrast.

More broadly, independent noisy measurements do not alone determine which estimator self-supervised reconstruction learns.
The loss and the predicted quantity must also satisfy the conditions of Section~\ref{subsec_loss}.
Even the MMSE estimate discards the signal variations that cannot be inferred from the input, which is what the power correction addresses.
The practical consequences depend on the measurement model, the noise statistics and the imaging task of interest.

In vitro, the networks sometimes struggle in estimating the local SNR in fully developed speckle.
The main reason is that they rely on contextual cues learned \invivo, which are not valid on phantoms.
Hence, they darken parts of the homogeneous background.
Separate input channels reduce this reliance on context, as expected from Section~\ref{subsec_multitx_network}.
The power correction compensates for the power lost to the conditional variance, but not for such errors.

The transfer experiment illustrates both the potential and the limits of the approach.
Without retraining, the networks improve image quality over DAS and the power correction largely restores the signal power in deep tissue.
But the correction overshoots near the surface, which shows that the power estimator does not transfer equally well across depths and probes.
Fine-tuning on the new probe may therefore be needed to address this issue.

This study has several limitations.
The few-insonification input is extracted from a 87-insonification acquisition rather than acquired with a dedicated high-frame-rate sequence.
We did not study the phase noise of the estimates, nor perform any Doppler experiment.
The results therefore support B-mode imaging only.
The \invivo carotid evaluation covers only three volunteers.
The second-probe evaluation relies on a small number of acquisitions.
N2I also estimates the full compound rather than an ideal noise-free image.
It cannot remove what remains coherent across all groups, such as reverberation and clutter, nor compensate for the point-spread function of coherent compounding.
Its reconstruction quality is therefore bounded by that of the full compound.

\section{Conclusion}
\label{sec_conclusion}
In this work, we studied which estimator self-supervised reconstruction actually learns, and applied the analysis to few-insonification UFUS imaging.
We formalized two conditions on the loss and its target under which training recovers the MMSE estimate of the noise-free target.
The losses proposed so far for UFUS do not meet these conditions, and supervised training keeps a fraction of the input noise that grows as the training sequences shorten.
We also showed that the MMSE estimate loses the signal power tied to the conditional variance.
We proposed a self-supervised power estimator, based on the Itakura--Saito divergence, to correct it.
Trained on disjoint insonification groups, with the insonifications as separate channels, the networks use three of 87 plane waves and improve on DAS and coherence-factor beamforming \invivo and on a held-out phantom.
They outperform supervised training by up to \SI{2.2}{\decibel} of TCR on short training sequences, as predicted, and the power estimator brings the signal power at depth to within \SI{1.5}{\decibel} of CC.
They also transfer to a second probe without retraining and run in real time.
These results show that the choice of loss and predicted quantity shapes self-supervised estimators, and support self-supervised training as a practical alternative to supervision for few-insonification UFUS imaging.

\section*{References}
\label{sec_references}
\bibliographystyle{IEEEtran}
\bibliography{IEEEabrv, tmi_bstctl, tmi_ssl_2026}

\vfill
\end{document}